\documentclass[reprint,aps,prd,nofootinbib,twocolumn,superscriptaddress,preprintnumbers]{revtex4-2}

\usepackage[T1]{fontenc}
\usepackage[usenames,dvipsnames]{xcolor}
\usepackage{aas_macros,graphicx,hyperref,mathrsfs,orcidlink}
\hypersetup{colorlinks=true,citecolor=red,linkcolor=red,urlcolor=blue}

\usepackage{ulem}

\usepackage{graphicx,amssymb,amsmath,amsthm,amsfonts,epstopdf,epsfig,epsf,times}

\usepackage{amsmath}

\usepackage{esint}

\newcommand{\be}{\begin{equation}}
\newcommand{\ee}{\end{equation}}
\newcommand{\bea}{\setlength\arraycolsep{2pt} \begin{eqnarray}}
\newcommand{\eea}{\end{eqnarray}}

\def\be{\begin{equation}}
\def\ee{\end{equation}}
\def\bag{\begin{aligned}}
\def\eag{\end{aligned}}
\def\bea{\begin{eqnarray}}
\def\eea{\end{eqnarray}}
\def\ba{\begin{array}}
\def\ea{\end{array}}

\def\bc{\begin{center}}
\def\ec{\end{center}}

\usepackage[caption=false]{subfig}
\usepackage{slashed,bbold,stmaryrd,booktabs,array,placeins}

\DeclareRobustCommand{\secref}[1]{\hyperref[#1]{Sec.~\ref*{#1}}}
\DeclareRobustCommand{\appref}[1]{\hyperref[#1]{Appendix~\ref*{#1}}}
\DeclareRobustCommand{\tabref}[1]{\hyperref[#1]{Table~\ref*{#1}}}
\DeclareRobustCommand{\figref}[1]{\hyperref[#1]{Fig.\ref*{#1}}}
\begin{document}

\title{Polarized images of inner-ISCO flows in rotating wormholes}

\author{Haiyu Wang}
\affiliation{Institute of Fundamental Physics and Quantum Technology, and School of Physical Science and Technology, \\Ningbo University, Ningbo, Zhejiang 315211, China}

\author{Zelin Zhang}
\affiliation{Institute of Fundamental Physics and Quantum Technology, and School of Physical Science and Technology, \\Ningbo University, Ningbo, Zhejiang 315211, China}
\affiliation{Zhejiang Key Laboratory of Extreme Universe, and BINGO Center, \\Ningbo University, Ningbo, Zhejiang 315211, China}

\author{Zhenyu Zhang}
\email{Contact author: zhangzhenyu@nbu.edu.cn}
\affiliation{Institute of Fundamental Physics and Quantum Technology, and School of Physical Science and Technology, \\Ningbo University, Ningbo, Zhejiang 315211, China}
\affiliation{Zhejiang Key Laboratory of Extreme Universe, and BINGO Center, \\Ningbo University, Ningbo, Zhejiang 315211, China}

\author{Bin Chen}
\email{Contact author: chenbin1@nbu.edu.cn}
\affiliation{Institute of Fundamental Physics and Quantum Technology, and School of Physical Science and Technology, \\Ningbo University, Ningbo, Zhejiang 315211, China}
\affiliation{Zhejiang Key Laboratory of Extreme Universe, and BINGO Center, \\Ningbo University, Ningbo, Zhejiang 315211, China}
\affiliation{School of Physics, and Center for High Energy Physics, Peking University, No.5 Yiheyuan Rd, Beijing 100871, China}

\begin{abstract}
We study polarized images of a thin equatorial flow traversing a rotating Simpson–Visser wormhole using an analytical accretion model. In our model, matter is supplied by an outer circular disk on the observer’s side and follows a geodesic inside the innermost stable circular orbit (ISCO), with energy and angular momentum fixed at their ISCO values. It continues to radiate after crossing the throat as it asymptotically approaches the opposite-side ISCO. We calculate the images by ray tracing and numerical polarization transport, and compare them with those of Kerr and black-bounce black holes. The opposite-side flow produces an additional polarized direct image inside the photon ring, while its higher-order images overlap with direct emission from the observer’s side and alter the net electric-vector position angle (EVPA). In particular, this contribution can reverse the sign of the EVPA offset from the radial direction within the direct image of the observer-side inner flow, relative to the observer-side signal alone, and shifts the net EVPA even where the direct emission originates in the outer circular disk. Our results offer guidance for future high-resolution polarimetric observations aimed at testing wormhole alternatives to black holes.
\end{abstract}

\maketitle

\section{Introduction}\label{sec:introduction}

Very long baseline interferometry (VLBI) now resolves emission on the scale of the gravitational radius of supermassive compact objects. The images of M87* and Sagittarius A* obtained by the Event Horizon Telescope (EHT) provide a direct way to test strong-field gravity \cite{EventHorizonTelescope:2019dse,EventHorizonTelescope:2022wkp}. Although consistent with Kerr black holes, their ring-like morphology does not by itself exclude all horizonless alternatives \cite{EventHorizonTelescope:2022xqj,Lamy:2018zvj}. This raises the question of whether an alternative compact object could produce similar images, and which features of the radiation could distinguish it from a black hole \cite{Bambi:2013nla,Wang:2020emr,Li:2014coa}.

Traversable wormholes offer one such possibility, with a throat through which matter and radiation can pass between two spacetime regions \cite{Morris:1988cz}. The Simpson--Visser metric provides a phenomenological framework connecting black-hole and wormhole geometries \cite{Simpson:2018tsi} and its rotating extension was subsequently constructed using the Newman--Janis procedure in \cite{Mazza:2021rgq}. This rotating extension allows us to compare wormhole images with those of Kerr black holes while accounting for rotational effects on both the emitting matter and photon propagation \cite{Mazza:2021rgq,Shaikh:2018kfv}. A central difference is how far the emitting flow remains visible as matter moves inward. For equatorial emission extending to a black-hole horizon, an inner shadow can appear, bounded by the direct lensed image of the equatorial horizon \cite{Chael2021innerShadow}. A traversable throat instead allows radiation from the opposite side to reach the observer, producing additional images \cite{Paul:2019trt,Schee:2021pdt,Cui:2026cfx,Chen:2024tss}. Thin-disk calculations have also found changes in brightness distributions and ring structure \cite{Guerrero:2021ues,Bambhaniya:2021ugr,Peng:2021osd,Olmo:2021piq,Huang:2023yqd,Macedo:2025ipc,Guo:2022iiy,Zhong:2026zrr}. The contrast between a horizon and a traversable throat directs attention to emission from the noncircular flow inside the innermost stable circular orbit (ISCO).

The ISCO need not mark the end of the radiation \cite{Mummery:2023tgh}: modelling of soft-state X-ray spectra has provided evidence for emission from inside the ISCO \cite{Mummery:2024mrq}. Including this emission can also help identify departures from Kerr in black-hole images \cite{Zhang:2023bzv}. For wormholes, general relativistic magnetohydrodynamic (GRMHD) simulations show that accreting gas can accumulate near the throat and drive an outflow into the opposite region \cite{Combi:2024ehi}. Radiative calculations based on simulations of rotating wormholes further show that emission close to the throat may even dominate the image \cite{Xia:2026lns}.

Polarization offers a further probe of the inner flow by providing information about magnetic fields and plasma beyond that available from total intensity \cite{EventHorizonTelescope:2021bee,EventHorizonTelescope:2024hpu,EventHorizonTelescope:2021btj,Zhang:2021hit,Qin:2022kaf,Huang:2026cjn,Chen:2026dqk}. Studies of inspiraling emitters in Kerr spacetime show how noncircular motion changes the polarization \cite{Chen:2024jkm,Ruales:2026xjb,Wang:2025btn}. Closer to the horizon, the synchrotron electric-vector position angle (EVPA) can approach a limiting pattern governed by the Kerr geometry and viewing direction under suitable magnetospheric conditions \cite{Hou:2024qqo,Chael:2026fhf,Hou:2026snq}. In static wormholes, polarized ring models reveal differences from black holes in strongly lensed and opposite-side images \cite{Delijski:2022jjj}.

In this work, we use a semi-analytical model to investigate how emission from beyond the throat changes polarized images in the rotating Simpson--Visser wormhole spacetime. Following thin-disk models of black-hole images \cite{Dokuchaev2019BrightestPoint,Gralla2020PhotonRing,Hou2022KerrMelvin,Meng:2025ivb,Yang:2025byw,Gralla:2019xty}, we join the observer-side outer circular disk to an inner geodesic flow with energy and angular momentum fixed at their ISCO values \cite{Mummery:2022ana}. The inner flow crosses the throat and asymptotically approaches the opposite-side ISCO in proper time, connecting the two inner emitting regions along one trajectory without introducing a second outer disk. Combining the analytical velocity and magnetic-field prescription with numerical ray tracing and polarization transport, we compare the images with those of Kerr and black-bounce black holes. By separating the Stokes contributions from the outer disk and the inner flow on each side, we identify the sources of the observed polarization features. Our results show that the opposite-side flow produces an additional direct image near the image center, while its higher-order emission changes the combined polarization even where the direct emission originates in the outer circular disk.

The paper is organized as follows. Section~\ref{sec:model} introduces the spacetime and the emitting flow. Section~\ref{sec:radiation} describes the radiation prescription, polarization transport, and image diagnostics. Section~\ref{sec:results} presents the image comparisons and identifies the emission responsible for the polarization features. Section~\ref{sec:discussion} summarizes the results and discusses their implications. Further details are provided in the Appendices. We use geometrized units $G=c=1$ and the metric signature $(-,+,+,+)$.

\section{Spacetime and a throat-crossing equatorial flow}
\label{sec:model}

\begin{figure*}[!tbp]
\centering
\includegraphics[width=0.98\textwidth]{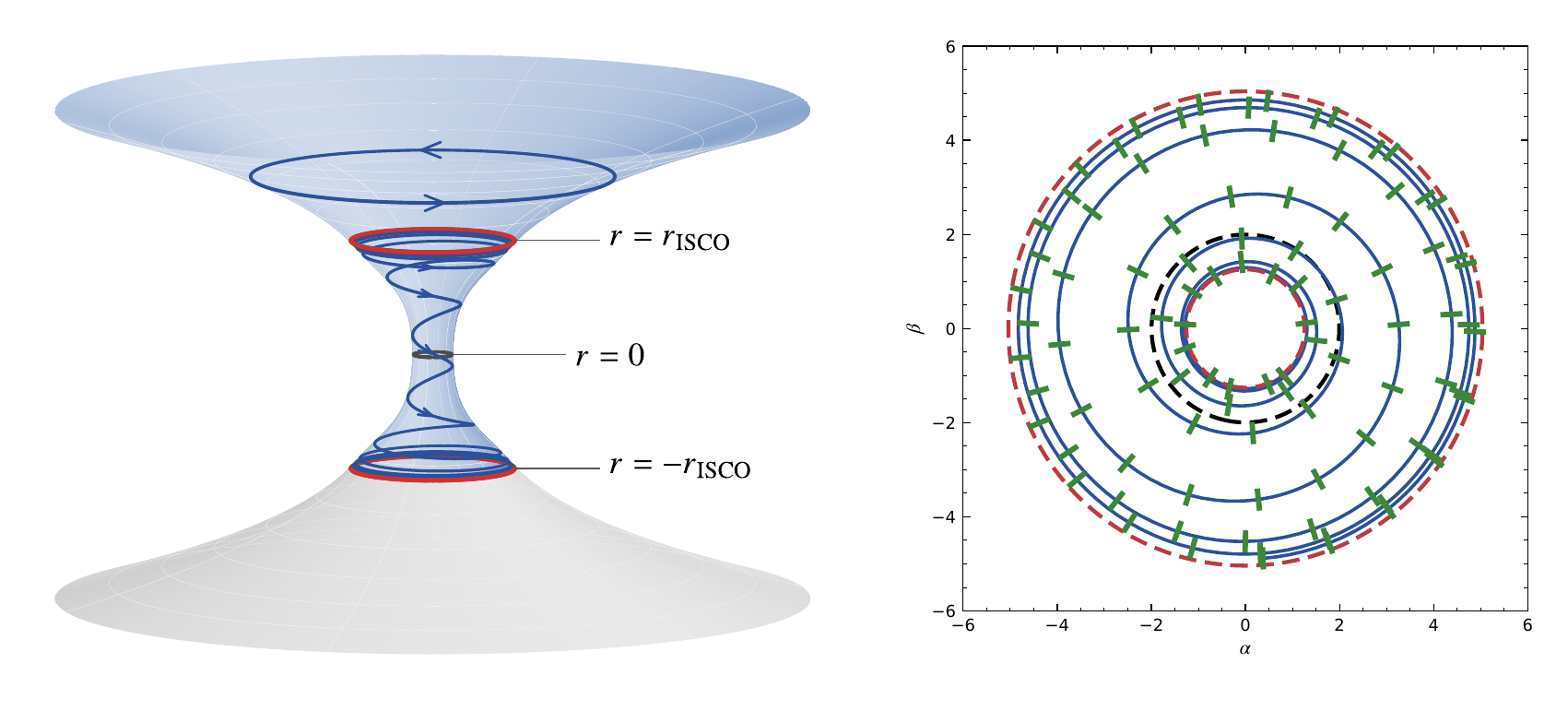}
\caption{Geometry and face-on appearance of the throat-crossing flow. Left: a schematic equatorial embedding. The blue-shaded surface marks the region occupied by the emitting flow; the gray surface beyond the opposite-side ISCO contains no emitting matter. Red rings mark the two ISCOs at $r=\pm r_{\rm ISCO}$, the dark gray ring marks the throat at $r=0$, and blue curves show circular motion on the observer's side and a trajectory continuing through the throat. Arrows indicate the direction of motion; the embedding height is an auxiliary coordinate. Right: direct image of an emitting trajectory for $a=0.5M$, $\ell=2M$, and observer inclination $\theta_{\rm o}=0.01^\circ$. The blue curve gives apparent positions and green ticks give polarization directions. The outer and inner red dashed circles mark the direct images of the observer-side and opposite-side ISCOs, respectively; the black dashed circle marks the throat. Screen coordinates are measured in units of $M$.}
\label{fig:flow-geometry}
\end{figure*}

We consider a geometrically thin equatorial flow in the rotating Simpson--Visser spacetime. Matter is supplied from the observer's side, follows circular orbits outside the ISCO, and enters a geodesic inflow inside it. In the wormhole geometry, this trajectory crosses the throat and approaches the opposite-side ISCO. We include radiation from the full inner trajectory, while leaving the region beyond the opposite-side ISCO empty. Figure~\ref{fig:flow-geometry} illustrates the flow and the direct image of a representative emitter. We first describe the geometry and orbital motion, and then specify where the flow emits.

\subsection{Geometry and the exterior ISCO}
\label{sec:geometry}

The rotating Simpson--Visser metric takes the following form in Boyer--Lindquist-type coordinates \cite{Mazza:2021rgq}:
\begin{equation}
\begin{aligned}
\mathrm ds^2={}&-\left(1-\frac{2M\varrho}{\Sigma}\right)\mathrm dt^2
+\frac{\Sigma}{\Delta}\mathrm dr^2+\Sigma\mathrm d\theta^2\\
&-\frac{4Ma\varrho\sin^2\theta}{\Sigma}\mathrm dt\,\mathrm d\phi
+\frac{A\sin^2\theta}{\Sigma}\mathrm d\phi^2,
\end{aligned}
\label{eq:metric}
\end{equation}
where
\begin{equation}
\begin{aligned}
\varrho&=\sqrt{r^2+\ell^2},\qquad \Sigma=\varrho^2+a^2\cos^2\theta,\\
\Delta&=\varrho^2-2M\varrho+a^2,\\
A&=(\varrho^2+a^2)^2-a^2\Delta\sin^2\theta.
\end{aligned}
\label{eq:metric-functions}
\end{equation}
Here $M$ and $a$ are the mass and rotation parameters, and $\ell$ controls the departure from Kerr. The signed coordinate $r$ distinguishes the two asymptotic regions. The auxiliary radius $\varrho$ reaches its minimum $\ell$ at the throat, $r=0$. Although several metric functions have the Kerr form when written in terms of $\varrho$, the radial line element is proportional to $\mathrm dr^2$. Consequently, changing $\ell$ changes the geometry and photon propagation.

For $0\leq a<M$, define
\begin{equation}
\varrho_\pm=M\pm\sqrt{M^2-a^2}.
\label{eq:rho-horizons}
\end{equation}
For $\ell=0$, the $r>0$ exterior reduces to Kerr. When $0<\ell<\varrho_+$, the outer horizon on the observer's side is located at $r_{\rm H}=\sqrt{\varrho_+^2-\ell^2}$; we refer to these geometries as black-bounce black holes. For $\ell>\varrho_+$, the horizons disappear and the throat connects two asymptotically flat regions. The value $\ell=\varrho_+$ marks the transition between these branches.

To describe the orbital motion, we consider an equatorial timelike geodesic with four-velocity $u^\mu=\mathrm dx^\mu/\mathrm d\tau$, where $\tau$ is proper time. Its conserved specific energy and axial angular momentum are $E=-u_t$ and $L=u_\phi$. The radial equation is
\begin{equation}
\begin{aligned}
\varrho^4(u^r)^2&=\mathcal R(\varrho;E,L),\\
\mathcal R&=[E(\varrho^2+a^2)-aL]^2
-\Delta[\varrho^2+(L-aE)^2].
\end{aligned}
\label{eq:timelike-potential}
\end{equation}
Away from the throat, $\partial_r=(r/\varrho)\partial_\varrho$, so the conditions for circular motion and marginal stability reduce to the Kerr conditions expressed in $\varrho$. For prograde circular orbits, the angular velocity, specific energy, and specific angular momentum are
\begin{equation}
\begin{aligned}
\Omega_{\rm K}&=\frac{\sqrt M}{\varrho^{3/2}+a\sqrt M},\\
E_{\rm K}&=\frac{\varrho^{3/2}-2M\sqrt\varrho+a\sqrt M}
{\varrho^{3/4}\sqrt{\varrho^{3/2}-3M\sqrt\varrho+2a\sqrt M}},\\
L_{\rm K}&=\frac{\sqrt M(\varrho^2-2a\sqrt{M\varrho}+a^2)}
{\varrho^{3/4}\sqrt{\varrho^{3/2}-3M\sqrt\varrho+2a\sqrt M}}.
\end{aligned}
\label{eq:circular-orbits}
\end{equation}
Let $\varrho_{\rm I}$ denote the prograde Kerr ISCO radius for the same $M$ and $a$. In the wormhole coordinates, the two corresponding orbits are located at
\begin{equation}
r=\pm r_{\rm ISCO},\qquad r_{\rm ISCO}=\sqrt{\varrho_{\rm I}^2-\ell^2}.
\label{eq:isco}
\end{equation}
Our wormhole flow requires
\begin{equation}
\varrho_+<\ell<\varrho_{\rm I}.
\label{eq:flow-domain}
\end{equation}
This range admits both a traversable throat and an exterior ISCO on each side. We use these exterior orbits to define the flow; possible circular orbits confined to the throat are not included.

\subsection{Matter motion and emission}
\label{sec:flow}

The observer is located in the $r>0$ region. Outside the observer-side ISCO, the fluid four-velocity is $u^\mu=u^t(1,0,0,\Omega_{\rm K})$, with
\begin{equation}
u^t=[-g_{tt}-2\Omega_{\rm K}g_{t\phi}
-\Omega_{\rm K}^2g_{\phi\phi}]^{-1/2}.
\end{equation}
Inside the ISCO we hold the constants of motion fixed at
\begin{equation}
E=E_{\rm I}\equiv E_{\rm K}(\varrho_{\rm I}),\qquad
L=L_{\rm I}\equiv L_{\rm K}(\varrho_{\rm I}),
\end{equation}
and choose the branch
\begin{equation}
u^r=-\frac{\sqrt{\mathcal R(\varrho;E_{\rm I},L_{\rm I})}}{\varrho^2}.
\label{eq:radial-flow}
\end{equation}
The temporal and azimuthal components follow from $u_t=-E_{\rm I}$ and $u_\phi=L_{\rm I}$, while $u^\theta=0$. We continue the negative-$u^r$ branch over $-r_{\rm ISCO}<r<r_{\rm ISCO}$. Its motion in the auxiliary radius is described by
\begin{equation}
\frac{\mathrm d\varrho}{\mathrm d\tau}=\frac{r}{\varrho}u^r.
\label{eq:rho-flow}
\end{equation}
The flow is inward in $\varrho$ for $r>0$ and outward for $r<0$, with $u^r$ remaining negative throughout. The change from inflow to outflow relative to $\varrho$ therefore follows from crossing the throat.

For the ISCO constants, the radial potential factorizes as
\begin{equation}
\mathcal R(\varrho;E_{\rm I},L_{\rm I})
=(1-E_{\rm I}^2)\varrho(\varrho_{\rm I}-\varrho)^3,
\label{eq:isco-factorization}
\end{equation}
giving
\begin{equation}
u^r=-\sqrt{1-E_{\rm I}^2}
\left(\frac{\varrho_{\rm I}-\varrho}{\varrho}\right)^{3/2}.
\label{eq:isco-flow}
\end{equation}
We regard a trajectory as starting just inside the observer-side ISCO, after a perturbation away from exact circular motion. Within the range in Eq.~\eqref{eq:flow-domain}, the radial velocity is finite at the throat and vanishes as the opposite-side ISCO is approached. The cubic zero of the potential makes this approach asymptotic in proper time. The same constants of motion do not permit continuation to $\varrho>\varrho_{\rm I}$ on that side.

For a wormhole, we include emission from the equatorial plane, $\theta=\pi/2$, over $-r_{\rm ISCO}<r<r_{\rm out}$, where \mbox{$r_{\rm out}=\sqrt{\varrho_{\rm out}^2-\ell^2}$} and $\varrho_{\rm out}=100M$. The circular disk occupies $r_{\rm ISCO}<r<r_{\rm out}$, and the continuous inner flow occupies $-r_{\rm ISCO}<r<r_{\rm ISCO}$. Radiation is included on both sides of $r=0$, with no separate disk at $r<-r_{\rm ISCO}$. For Kerr and black-bounce black holes, the emitting flow instead extends from the same outer auxiliary radius down to a cutoff just outside the horizon.

\section{Polarized emission and image construction}
\label{sec:radiation}

We construct polarized images by combining backward ray tracing with numerical polarization transport. The horizontal and vertical screen coordinates are denoted by $\alpha$ and $\beta$, respectively, and the observer inclination $\theta_{\rm o}$ is measured from the rotation axis.

\subsection{Ray tracing and intensity weights}
\label{sec:raytracing}

For a future-directed photon momentum $k^\mu$, the radial motion is governed by the null potential
\begin{equation}
\begin{aligned}
\mathcal R_\gamma={}&[E_\gamma(\varrho^2+a^2)-aL_\gamma]^2\\
&-\Delta[Q_\gamma+(L_\gamma-aE_\gamma)^2].
\end{aligned}
\label{eq:null-potential}
\end{equation}
Here $E_\gamma$, $L_\gamma$, and $Q_\gamma$ are the conserved photon energy, axial angular momentum, and Carter constant, respectively.

Each screen position defines a null geodesic traced backward to the equatorial flow. We label successive equatorial crossings along the ray by $n=0,1,\ldots$. Crossings outside the emitting domain contribute no intensity. The direct image is the $n=0$ contribution, which may originate on either side of the throat. We construct the total image by summing the contributions with $n=0,1,2,3$, neglecting still higher orders because their emission is concentrated in a very narrow photon-ring region.

To assign an observed intensity to each emitting crossing, we first calculate the observed-to-emitted frequency ratio:
\begin{equation}
g_n=\frac{(-k_\mu u^\mu_{\rm o})_{\rm o}}
{(-k_\mu u^\mu)_{n}}.
\end{equation}
Here $u^\mu_{\rm o}$ is the four-velocity of the static observer, and the subscripts $\mathrm o$ and $n$ indicate evaluation at the observer and the $n$th crossing, respectively. The optically thin intensity contribution is prescribed as
\begin{equation}
\begin{aligned}
I_n&=g_n^3J(\varrho_n),\\
J(\varrho)&=\exp\left[-\frac{z^2}{2}-2z\right],\qquad
z=\ln\frac{\varrho}{\varrho_+}.
\end{aligned}
\label{eq:intensity}
\end{equation}
Here $\varrho_n$ is the auxiliary radius of the $n$th crossing. We use the same emissivity $J(\varrho)$ in each spacetime and on both sides of the wormhole, assigning unit geometrical weight to each emitting crossing.

The limiting photon trajectories determine the critical curve, including any throat-supported photon orbits. The dark region in an image also depends on whether the rays encounter emitting matter. In our model, rays crossing the throat can carry radiation from the negative-$r$ flow. Emission can therefore remain visible inside the direct image of the throat. We concentrate on the polarization inside the main bright ring.

\subsection{Magnetic-field direction and polarization transport}
\label{sec:field}

To determine the polarization direction at each emitting crossing, we first specify the direction of the comoving magnetic-field four-vector $b^\mu$. For the inner flow, we use a stationary, axisymmetric ideal-MHD configuration with negligible vertical field \cite{Ruffini:1975ne,Li:2002ti,Hou:2023bep}:
\begin{equation}
b^\mu=-\frac{\Psi}{\sqrt{-g}\,u^r}
\left[(u_t+\Omega_Bu_\phi)u^\mu+
\delta^\mu_t+\Omega_B\delta^\mu_\phi\right],
\label{eq:field}
\end{equation}
Here $g$ is the metric determinant, $\Psi$ specifies a magnetic-flux normalization, and $\Omega_B$ is the field-line angular velocity. We choose $\Omega_B=0$ and $\Psi=1$. We evaluate this expression using the same branch of $u^r$ on both sides of the throat.

In the circular disk, the field is toroidal in the comoving frame. We specify its direction directly, without evaluating the factor $1/u^r$ in Eq.~\eqref{eq:field}:
\begin{equation}
b^\mu_{\rm tor}\ \propto\
\left(-\frac{u_\phi}{u_t},0,0,1\right),
\label{eq:toroidal-field}
\end{equation}
This vector is orthogonal to the circular four-velocity and agrees, up to normalization and sign, with the limiting direction of Eq.~\eqref{eq:field} as the radial motion vanishes.

The emitted linear polarization is perpendicular to the photon direction and the magnetic field in the fluid rest frame. A covariant expression for this direction is
\begin{equation}
f^\mu_{\rm em}\ \propto\
\varepsilon^{\mu\nu\rho\sigma}u_\nu k_\rho b_\sigma.
\label{eq:emission-polarization}
\end{equation}
Here $\varepsilon^{\mu\nu\rho\sigma}$ is the spacetime Levi-Civita tensor. Since linear polarization specifies an unoriented axis, an overall sign or nonzero normalization factor in $f^\mu_{\rm em}$ has no effect on the EVPA.

For $a\ell\ne0$, the rotating Simpson--Visser spacetime is generically not algebraically special \cite{Mazza:2021rgq}, so the usual Kerr Penrose--Walker construction is unavailable. We therefore calculate the polarization by numerical parallel transport, using the same procedure for the Kerr reference images. Along the backward ray, with past-directed tangent $q^\mu=-k^\mu$, we parallel transport the observer-screen basis vectors $e^\mu_{(\alpha)}$ and $e^\mu_{(\beta)}$:
\begin{equation}
q^\nu\nabla_\nu e^\mu_{(A)}=0,
\qquad A\in\{\alpha,\beta\}.
\label{eq:transport}
\end{equation}
Here $\nabla_\nu$ is the metric-compatible covariant derivative. Parallel transport preserves scalar products. We can therefore obtain the observed polarization at each emitting crossing by projecting onto the transported screen basis:
\begin{equation}
\mathcal F_{A,n}=f_{{\rm em},n\,\mu}e^\mu_{(A),n},\qquad
\chi_n=\arg(\mathcal F_{\alpha,n}+i\mathcal F_{\beta,n}).
\label{eq:screen-polarization}
\end{equation}
The EVPA $\chi_n$ is measured from the horizontal screen direction and is defined modulo $\pi$. Transport details are given in Appendix~\ref{app:transport}.

The right panel of Fig.~\ref{fig:flow-geometry} illustrates the direct image obtained with this construction for an emitter following the throat-crossing trajectory. The apparent trajectory winds from the outer red dashed circle, representing the observer-side ISCO, toward the inner red dashed circle, representing the opposite-side ISCO. It crosses the black dashed image of the throat and remains visible inside it. The green polarization ticks are approximately radial in this face-on view, with a varying angular offset along the trajectory.

\subsection{Stokes sums and radial polarization diagnostics}
\label{sec:diagnostics}

To combine radiation reaching the same screen position, we sum its Stokes intensity $I$ and linear-polarization parameters $Q$ and $U$, defined in the screen basis. Taking the intrinsic linear-polarization fraction of each contribution to be unity gives
\begin{equation}
I=\sum_n I_n,\qquad
P\equiv Q+iU=\sum_n I_ne^{2i\chi_n}.
\label{eq:stokes}
\end{equation}
Here $P$ is the complex linear polarization. The observed EVPA and linear-polarization fraction are
\begin{equation}
\chi=\frac12\arg P,\qquad p_{\rm L}=\frac{|P|}{I}.
\label{eq:total-evpa}
\end{equation}
We sum the Stokes parameters before calculating the polarization angle. Contributions with different polarization directions can partially cancel in $P$, reducing $p_{\rm L}$, and the EVPA is undefined at $P=0$.

Let $R$ and $\varphi$ denote the screen radius and azimuth, with $\alpha=R\cos\varphi$ and $\beta=R\sin\varphi$. We measure polarization relative to the radial screen direction through
\begin{equation}
\chi_{\rm net}=\frac12\arg(Pe^{-2i\varphi}).
\label{eq:relative-evpa}
\end{equation}
The subscript $\mathrm{net}$ denotes the offset from the radial screen direction.

For inclined images, we extend this description from individual screen positions to whole annuli using the second azimuthal mode \cite{Palumbo:2020flt}:
\begin{equation}
\beta_2(R)=
\frac{\displaystyle\int_0^{2\pi}P(R,\varphi)e^{-2i\varphi}\,\mathrm d\varphi}
{\displaystyle\int_0^{2\pi}I(R,\varphi)\,\mathrm d\varphi}.
\label{eq:beta2}
\end{equation}
The factor $e^{-2i\varphi}$ expresses the polarization relative to the radial direction before the Stokes signals are added around the annulus. The phase of $\beta_2$ describes the orientation of this component, while its magnitude measures its strength relative to the annular intensity. Purely radial and azimuthal patterns have phases $0$ and $\pi$, respectively.

\section{Polarization signatures of the flow inside the ISCO}
\label{sec:results}

We now examine how radiation from the throat-crossing inner flow changes the polarized image relative to the black-hole cases. All figures use $M=1$ and prograde motion. Our main wormhole examples have $\ell=2$, and the EVPA comparisons also include a black-bounce black hole with $\ell=1$. We first compare the images and their EVPA profiles, and then use the source-region decomposition to identify the radiation responsible for the differences. We then examine the annular polarization at finite inclination. Additional intensity and spin profiles are given in Appendix~\ref{app:additional-profiles}.

\subsection{Intensity and polarization maps}
\label{sec:images}

\begin{figure*}[!tbp]
\centering
\includegraphics[width=0.98\textwidth]{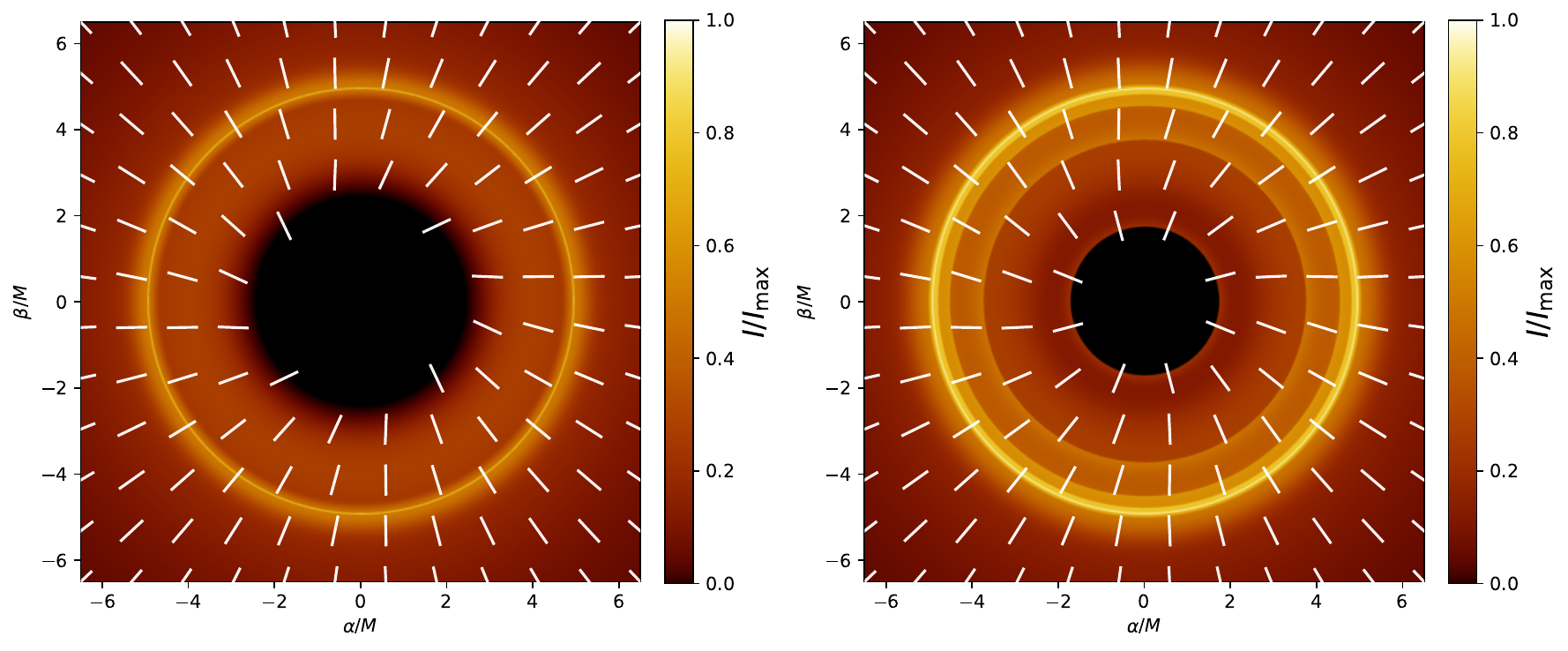}
\caption{Intensity and polarization maps for Kerr (left) and the wormhole with $\ell=2$ (right), at $a=0.9$ and $\theta_{\rm o}=0.01^\circ$. Both panels show the central part of the total image. The color bars give $I/I_{\max}$, normalized separately for each image. Equal-length white ticks show the total EVPA and do not encode polarized intensity. The wormhole flow radiates on both sides of the throat.}
\label{fig:images}
\end{figure*}

Figure~\ref{fig:images} shows the central part of the intensity and polarization maps for Kerr and the wormhole at $a=0.9$ and $\theta_{\rm o}=0.01^\circ$. The background colors show the intensity distribution, while the equal-length ticks display the polarization direction without indicating the strength of the polarized signal. Both images contain a prominent outer ring with approximately radial polarization. The clearest difference lies inside the ring, where the wormhole produces additional emitting structure and a smaller central dark region.

Horizontal intensity cuts in Appendix~\ref{app:intensity} resolve the additional inner peaks and shoulders in the wormhole image. These features arise in a model whose emissivity continues through $r=0$. Their positions depend on the lensing map, the frequency shifts, and which equatorial crossings lie within the emitting region. In particular, a small screen radius does not select a unique emission radius: radiation from different parts of the disk can reach the same line of sight.

\subsection{Direct and total polarization}
\label{sec:evpa}

\begin{figure*}[!tbp]
\centering
\includegraphics[width=0.98\textwidth]{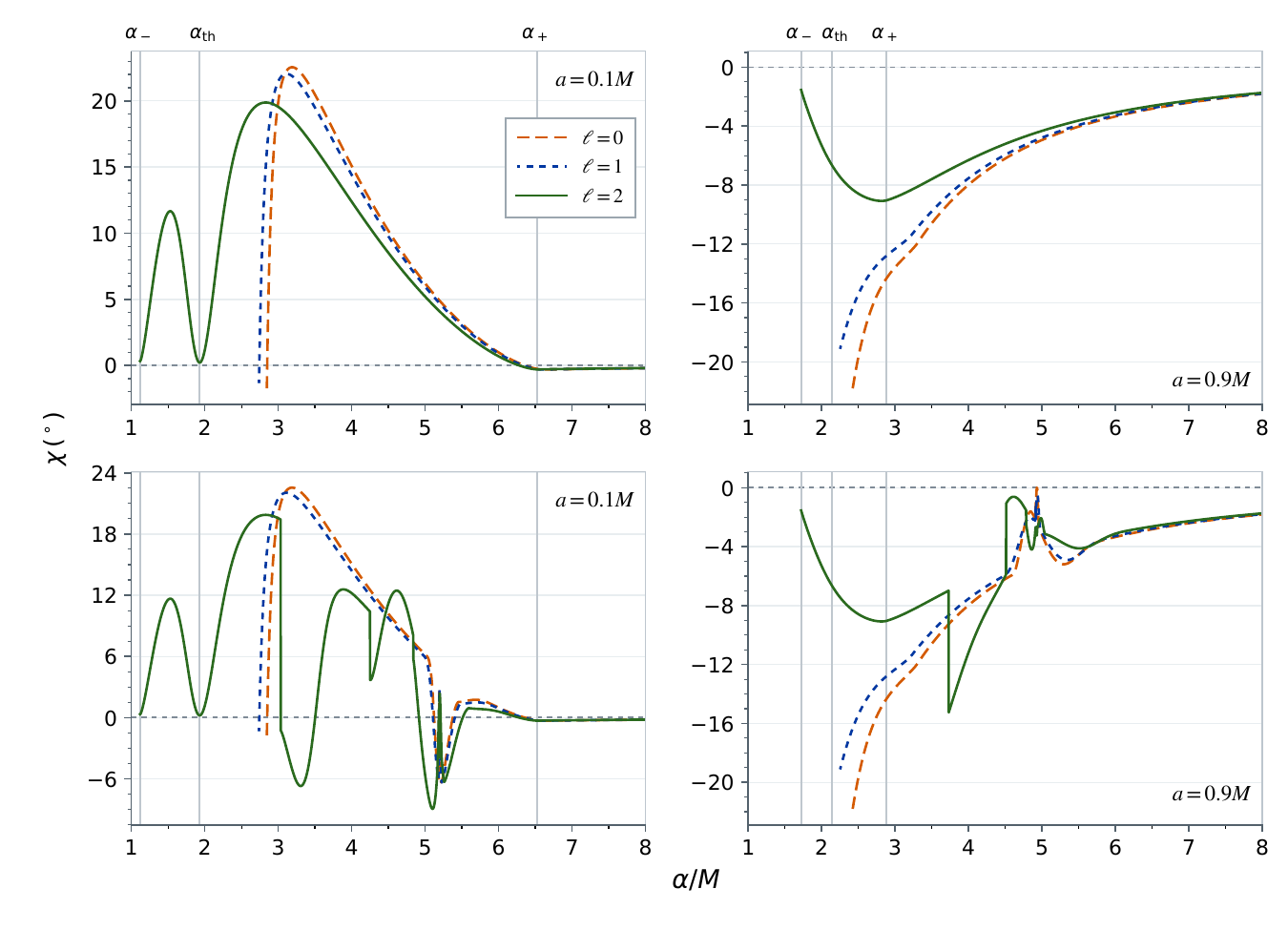}
\caption{EVPA along $\beta=0$ and $\alpha>0$ at $\theta_{\rm o}=0.01^\circ$. The left and right columns show $a=0.1$ and $0.9$, respectively. The upper and lower rows show the direct-image and total EVPA profiles, respectively. Orange, blue, and green curves distinguish Kerr ($\ell=0$), a black-bounce black hole ($\ell=1$), and the wormhole ($\ell=2$). The vertical lines at $\alpha_-$, $\alpha_{\rm th}$, and $\alpha_+$ mark the direct images of the wormhole source radii $r=-r_{\rm ISCO}$, $0$, and $+r_{\rm ISCO}$, respectively. The same direct-image positions are repeated in the lower row as references.}
\label{fig:evpa}
\end{figure*}

In Fig.~\ref{fig:evpa}, we compare the EVPA along the positive horizontal screen axis for $a=0.1$ and $0.9$. Along this cut, the screen azimuth is $\varphi=0$, so the EVPA is also the offset from the radial direction. The upper and lower rows show the direct-image and total EVPA profiles, respectively. The positions $\alpha_-$, $\alpha_{\rm th}$, and $\alpha_+$ mark the direct images of the wormhole's opposite-side ISCO, throat, and observer-side ISCO, respectively. Kerr and black-bounce profiles remain close over much of their common emitting range. The wormhole profiles extend to smaller screen radii and exhibit a different sequence of extrema.

The direct-image EVPA profile of the wormhole at $a=0.1$ has two positive peaks separated by a minimum close to $\alpha_{\rm th}$. The inner peak lies between $\alpha_-$ and $\alpha_{\rm th}$, while the broader outer peak lies between $\alpha_{\rm th}$ and $\alpha_+$. At $a=0.9$, the two-peak structure is replaced by a predominantly negative curve with a broad minimum. The difference from Kerr therefore changes in both sign and shape with spin. We also examine the direct-image polarization of emission at the throat in Appendix~\ref{app:throat-flow}.

Higher-order emission introduces further structure into the total EVPA. At low spin, positive and negative excursions appear where the direct profile is smooth, while the high-spin profile acquires a sharp change at small screen radii. These features reflect the superposition of radiation with different polarization directions along the same line of sight. The total EVPA therefore depends on the relative directions and weights of the direct and higher-order contributions. Sharp changes can also occur when an equatorial crossing enters or leaves the finite emitting region as the screen position varies, so individual spikes need not represent distinct geometric structures.

The profiles approach one another at larger screen radii. The main distinction in this comparison therefore occurs at small screen radii, where the extended emitting domain and the overlap of image orders are most evident. To determine which EVPA changes arise from radiation emitted beyond the throat, we separate the contributions by source region in Sec.~\ref{sec:origin}.

\subsection{Origin of the polarization features}
\label{sec:origin}

To identify the origin of the EVPA features, we distinguish radiation from the outer circular disk, the inner flow on the observer's side, and the inner flow beyond the throat. This separates the effect of matter that has crossed the throat from the contributions emitted before the passage.

At each screen position, we add the Stokes parameters $Q$ and $U$ from crossings in the same part of the flow and then calculate its EVPA. We perform this decomposition for both the direct and total images. The combined EVPA is obtained by adding the Stokes signals from all three regions before calculating the polarization angle. This procedure allows us to trace a feature in the image back to the matter that emits it, even when radiation from different regions reaches the same screen position.

\begin{figure*}[!tbp]
\centering
\includegraphics[width=0.98\textwidth]{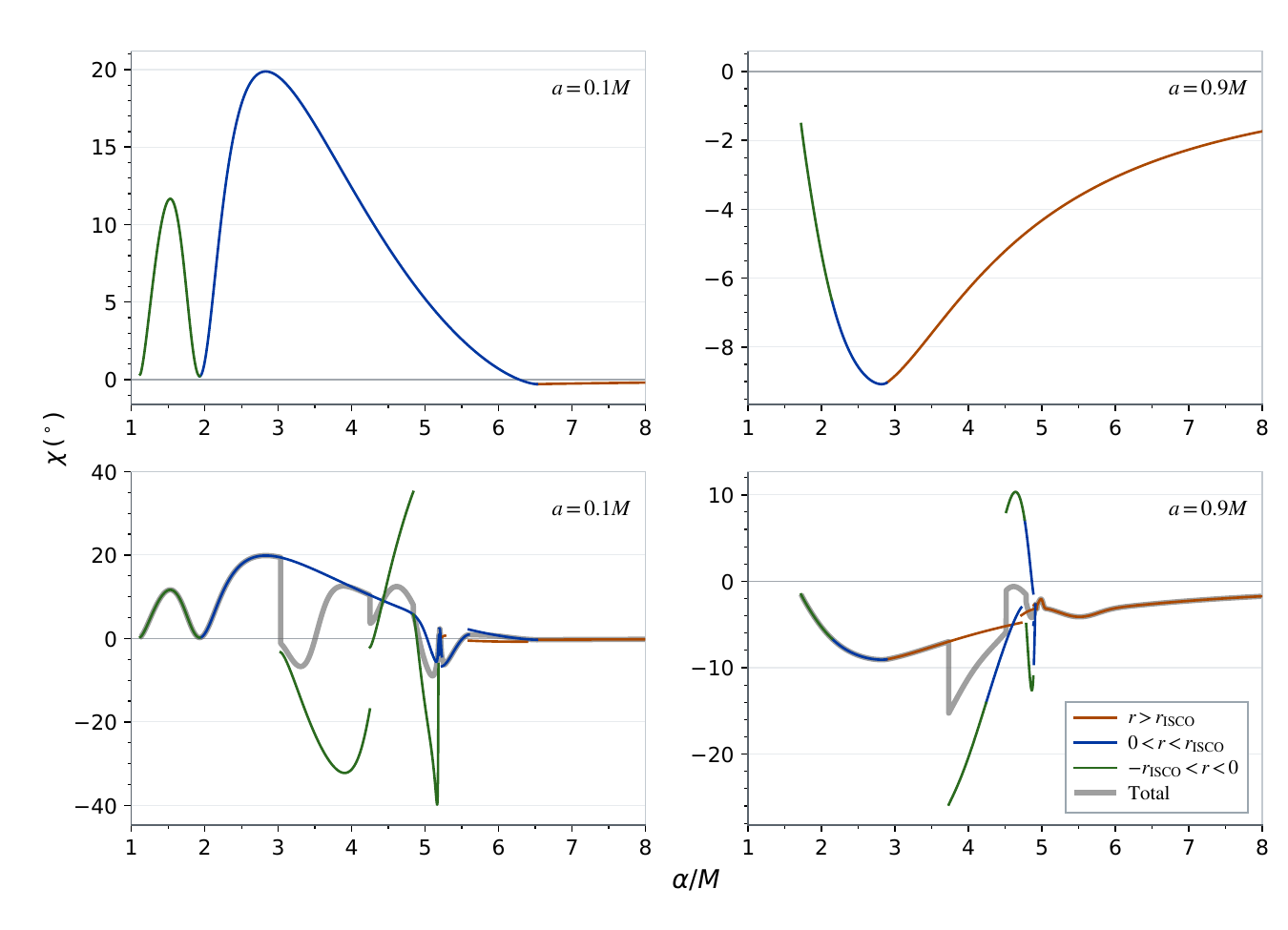}
\caption{Source-region decomposition of the EVPA for $\ell=2$ and $\theta_{\rm o}=0.01^\circ$, along $\beta=0$ and $\alpha>0$. The left and right columns show $a=0.1$ and $0.9$, respectively. The upper and lower rows show the direct-image and total EVPA profiles, respectively. Orange, blue, and green curves denote the observer-side circular disk ($r>r_{\rm ISCO}$), observer-side inner flow ($0<r<r_{\rm ISCO}$), and opposite-side inner flow ($-r_{\rm ISCO}<r<0$). For each region, $Q$ and $U$ are summed before the EVPA is calculated. Thick gray solid curves in the lower row show the EVPA of the combined signal. The legend in the lower-right panel applies to all four panels. Opposite-side emission reverses the EVPA offset relative to the observer-side signal in part of the lower-left panel and shifts it away from the outer-disk value in the lower-right panel. The vertical scales differ between panels.}
\label{fig:source-decomposition}
\end{figure*}

Figure~\ref{fig:source-decomposition} presents the decomposition along $\beta=0$ as a function of $\alpha/M$, at $\ell=2$ and $\theta_{\rm o}=0.01^\circ$. The columns show $a=0.1$ and $0.9$. In the upper row, each position in the direct image receives emission from at most one crossing, and its total EVPA coincides with that of the corresponding source region. The colors therefore identify the emission sites of the direct-image features.

For $a=0.1$, the opposite-side inner flow produces the narrow peak near $\alpha/M\simeq1.5$, reaching about $12^\circ$. The observer-side inner flow produces the broader peak near $\alpha/M\simeq2.8$, reaching about $20^\circ$, and the circular disk supplies the outer tail beyond $\alpha/M\simeq6.5$. The two peaks thus originate on opposite sides of the throat. At $a=0.9$, the opposite-side flow again supplies the innermost segment, but the combined direct profile is predominantly negative. Its minimum lies in the observer-side inner-flow segment, and the circular-disk contribution begins near $\alpha/M\simeq2.9$. Even relatively small image radii can therefore receive direct radiation from outside the ISCO.

The lower row shows that opposite-side radiation can reverse the sign of the local EVPA offset from the radial direction. At $a=0.1$, the observer-side inner-flow EVPA is positive around $\alpha/M\simeq3.1$--$3.5$, whereas the total EVPA is negative. Only the two inner regions contribute in this interval, so the opposite-side emission changes the sign of the summed Stokes $U$. This reversal occurs through the addition of differently oriented radiation at fixed spin and magnetic-field prescription.

Higher-order images also extend this influence to lines of sight whose direct emission originates outside the ISCO. At $a=0.9$, the opposite-side contribution around $\alpha/M\simeq3.8$--$4.2$ moves the total EVPA below the circular-disk profile. The direct image at these positions already comes from the observer-side outer disk. Radiation from the inner flow reaches the same screen positions through higher-order images and changes their combined polarization. The polarimetric influence of the opposite-side flow therefore extends beyond its innermost direct-image segment.

The source decomposition shows that the EVPA reversal and the shift from the outer-disk profile arise from the addition of opposite-side radiation. To determine how much polarized emission accompanies these angular changes, we next examine the net polarized intensity and the cancellation between contributions in the same regions of the image.

\subsection{Intensity and linear polarization}
\label{sec:signal-strength}

\begin{figure*}[!tbp]
\centering
\includegraphics[width=0.98\textwidth]{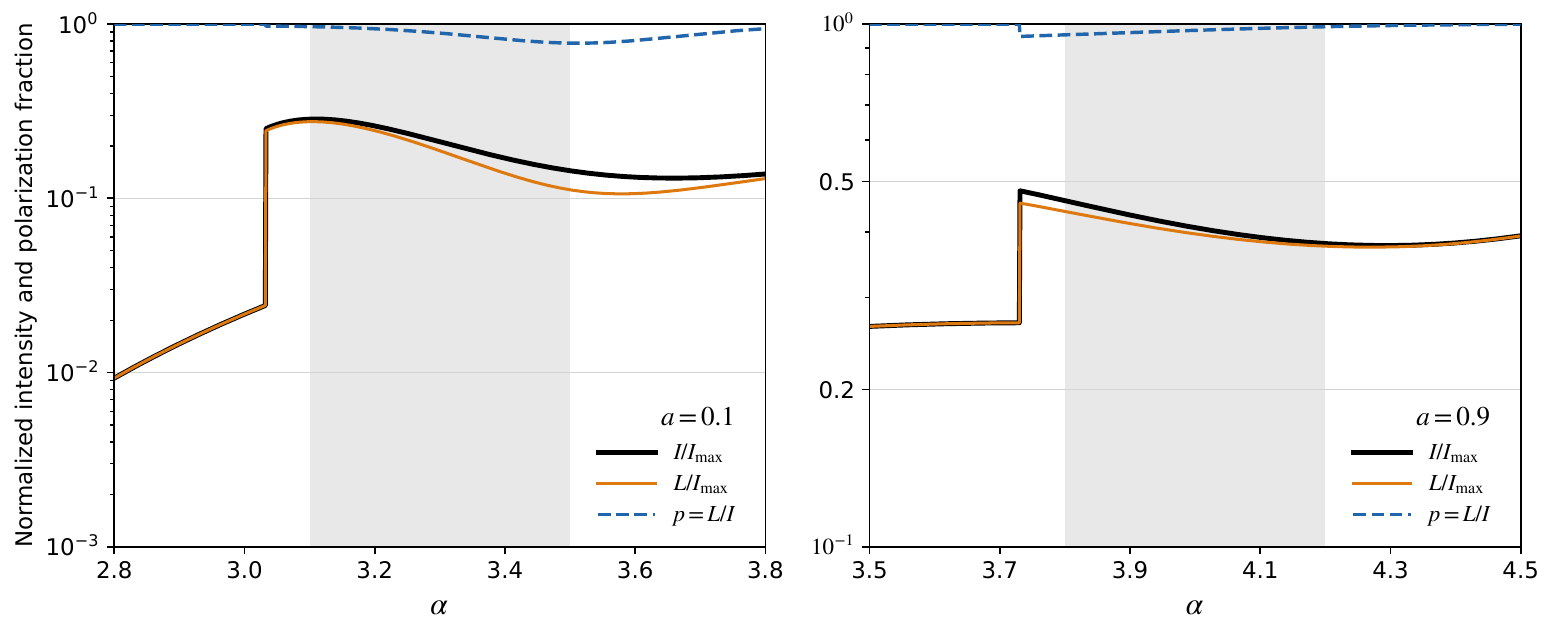}
\caption{Total intensity and linear polarization along $\beta=0$ for $a=0.1$ (left) and $a=0.9$ (right), with $M=1$, $\ell=2$, and $\theta_{\rm o}=0.01^\circ$. The curves show the total intensity $I/I_{\max}$ (black solid), net linearly polarized intensity $L/I_{\max}$ (orange solid), and linear-polarization fraction $p_{\rm L}=L/I$ (blue dashed, labeled $p$). We sum the Stokes parameters of the direct and higher-order images before evaluating $L=\sqrt{Q^2+U^2}$. For each spin, $I_{\max}$ is the maximum total intensity along $1\leq\alpha/M\leq8$. The gray intervals mark the EVPA sign reversal at $3.1\leq\alpha/M\leq3.5$ and the shift from the outer-disk EVPA at $3.8\leq\alpha/M\leq4.2$, as identified in Fig.~\ref{fig:source-decomposition}. The vertical axes in both panels are logarithmic, with different ranges.}
\label{fig:signal-strength}
\end{figure*}

Figure~\ref{fig:signal-strength} shows the total intensity $I$, net linearly polarized intensity $L=\sqrt{Q^2+U^2}=|P|$, and polarization degree $p_{\rm L}=L/I$ along the same screen cut as Fig.~\ref{fig:source-decomposition}. We sum the Stokes parameters of the direct and higher-order images before calculating $L$. For each spin, both $I$ and $L$ are normalized by the maximum total intensity on $1\leq\alpha/M\leq8$. Since each individual contribution has unit intrinsic polarization in Eq.~\eqref{eq:stokes}, the reduction of $p_{\rm L}$ from unity measures the cancellation among the contributions.

For $a=0.1$, the gray interval $3.1\leq\alpha/M\leq3.5$ selects the EVPA sign reversal discussed in Sec.~\ref{sec:origin}. In this region, the total intensity is about $0.14$--$0.29$ of the profile maximum, while the linearly polarized intensity is about $0.11$--$0.28$. The polarization degree decreases from about $0.97$ to $0.78$ across the interval. Thus, the change in sign occurs while the net polarized intensity remains appreciable. The opposite-side contribution changes the orientation of the combined polarization without canceling most of its amplitude.

For $a=0.9$, the gray interval $3.8\leq\alpha/M\leq4.2$ corresponds to the shift of the total EVPA away from the outer-disk value. Here, $I/I_{\max}\simeq0.38$--$0.46$ and $L/I_{\max}\simeq0.38$--$0.44$, while $p_{\rm L}\simeq0.95$--$0.99$. The intensity and polarized-intensity curves nearly coincide, indicating weak cancellation. Although the direct emission comes from the outer circular disk, the additional radiation from the opposite-side inner flow changes its observed polarization direction while leaving a strongly polarized combined signal.

Together with the source decomposition, these profiles show that the EVPA reversal and shift are accompanied by substantial net polarized emission. The angular features are therefore well defined and do not arise from a vanishing polarization amplitude. The inner flow can alter the polarization direction in the overlap regions while retaining much of the polarized intensity.

\subsection{Polarization at finite inclination}
\label{sec:beta-results}

\begin{figure*}[!tbp]
\centering
\includegraphics[width=0.98\textwidth]{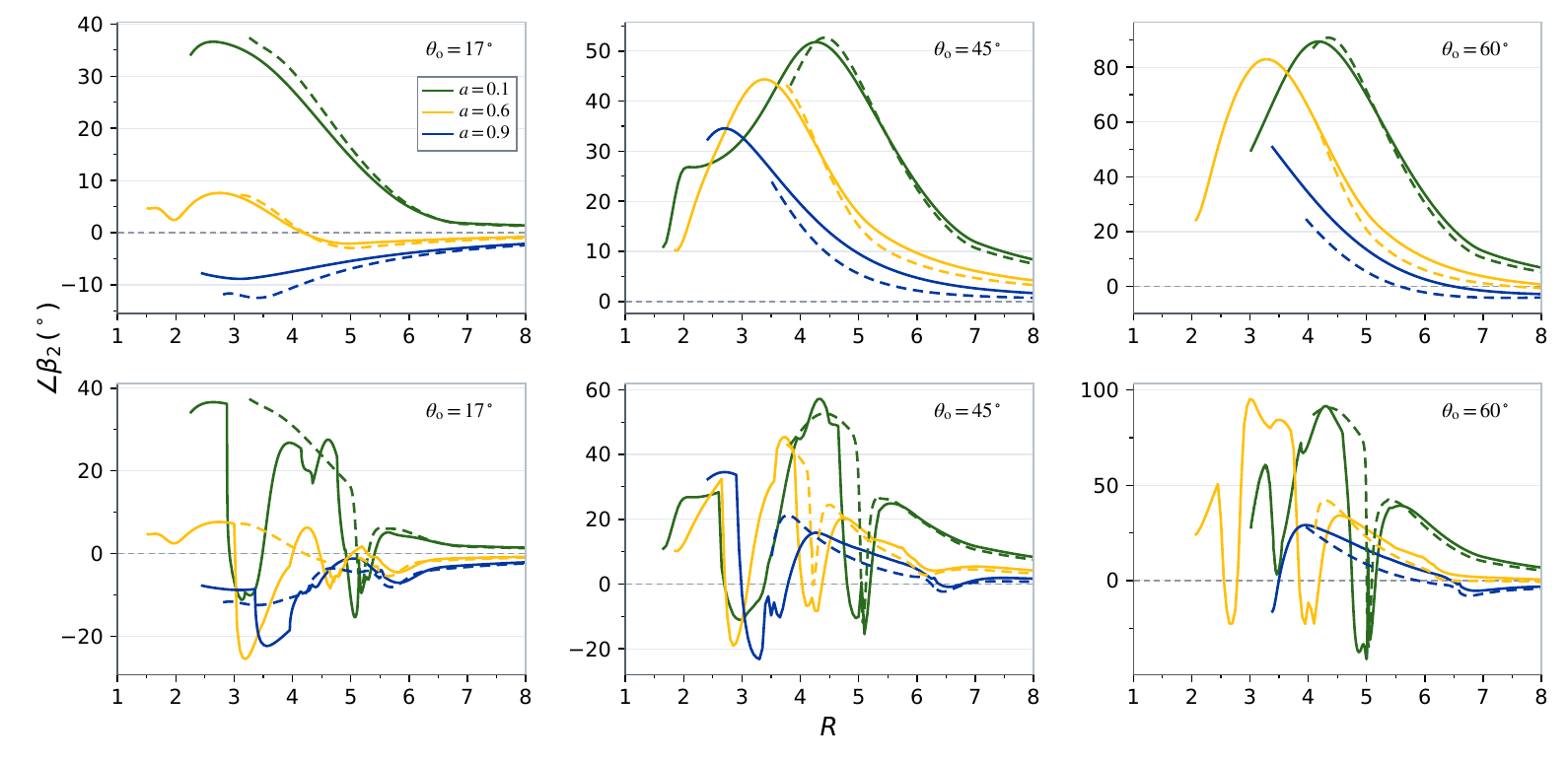}
\caption{Phase of the annular polarization mode $\beta_2(R)$ for the wormhole with $\ell=2$ (solid) and Kerr (dashed). Green, orange, and blue curves denote $a=0.1$, $0.6$, and $0.9$, respectively, with the color legend in the upper-left panel applying throughout. Columns show $\theta_{\rm o}=17^\circ$, $45^\circ$, and $60^\circ$. The upper and lower rows show the phases for the direct and total images, respectively. The mode is defined in Eq.~\eqref{eq:beta2}, with screen radius $R$ measured in units of $M$. Its phase, labeled $\angle\beta_2$, is plotted in degrees; the vertical ranges differ between panels.}
\label{fig:beta-radial}
\end{figure*}

We next compare the wormhole and Kerr images away from the face-on view, at observer inclinations $\theta_{\rm o}=17^\circ$, $45^\circ$, and $60^\circ$. At finite inclination, the polarization varies around the image, and a single horizontal cut samples only part of this structure. We therefore use the annular mode $\beta_2(R)$ defined in Eq.~\eqref{eq:beta2} to combine the Stokes signals over screen azimuth. Figure~\ref{fig:beta-radial} compares its phase at $a=0.1$, $0.6$, and $0.9$, using the direct and total images.

The direct-image profiles in the upper row vary smoothly over most of their range. At $17^\circ$, the low-spin wormhole has a broad positive maximum, while the high-spin profile is negative. Increasing the inclination to $45^\circ$ and $60^\circ$ produces broad positive phases for all three spins. The wormhole profiles extend to smaller screen radii than their Kerr counterparts, and the high-spin curves also differ over their common radial range. Thus, inclination changes the shape and sign of the annular polarization phase, while differences between the two geometries remain visible.

Adding higher-order emission changes the inner phase profiles substantially. At $17^\circ$, the phase of the low-spin wormhole decreases and then rises again around $R\simeq3M$, while the intermediate-spin profile develops a deep negative minimum. These structures are absent from the corresponding direct-image profiles. The total profiles at $45^\circ$ and $60^\circ$ also show pronounced changes at small screen radii. For example, at $a=0.6$ and $\theta_{\rm o}=60^\circ$, the wormhole phase becomes negative near $R\simeq4M$, while the Kerr phase remains positive. Farther out, the curves become smoother and approach one another.

The comparison shows that the polarization differences extend beyond the face-on view and remain present after integration over screen azimuth. Higher-order emission modifies the annular polarization phase as well as the local EVPA examined above. The source decomposition in Sec.~\ref{sec:origin} explains the local changes for the face-on examples, whereas the annular profiles characterize the combined pattern at finite inclination. Since Fig.~\ref{fig:beta-radial} displays the phase, the depth of a phase excursion alone does not determine the polarized amplitude in that annulus.

\section{Summary and discussion}
\label{sec:discussion}

In this paper, we compared polarized images of the flow inside the ISCO in a rotating Simpson--Visser wormhole with those of Kerr and black-bounce black holes using an analytical flow model with numerical ray tracing and polarized radiative transport. We found that the wormhole direct image extended farther inward than the corresponding black-hole direct images and exhibited a different radial EVPA structure. In the face-on, low-spin case, the wormhole EVPA profile showed two positive peaks. By separating the emission from the two sides, we traced the narrow inner peak to the opposite-side flow and the broader outer peak to the observer-side inner flow. At high spin, this two-peak structure was replaced by a predominantly negative EVPA profile.

We then summed the Stokes parameters of the direct and higher-order images to combine radiation from both sides at each screen position. In the low-spin case, we found that the opposite-side contribution locally reversed the sign of the EVPA offset from the radial direction relative to the observer-side signal alone. This reversal occurred within the direct image of the observer-side inner flow. In the high-spin case, the same superposition also shifted the EVPA where the direct emission came from the outer circular disk. Our polarized-intensity profiles showed that these regions retained appreciable net linear polarization, so the angle changes did not result from a vanishing polarized signal. The opposite-side flow therefore affected the polarization beyond its additional direct image.

We extended the comparison to finite inclinations and examined the polarization after integrating the Stokes signals around each screen annulus. We found that the phase profiles of the annular polarization mode $\beta_2$ remained different between the wormhole and Kerr images. Higher-order emission produced intervals with opposite phase signs in the two geometries. Our results thus showed that the polarization differences were not confined to the face-on view or to individual image positions.

Our work has several limitations that suggest directions for future research. We confined the emission to a thin equatorial flow and adopted the same emissivity profile on both sides of the throat. Future work should examine how finite disk thickness and different emissivity profiles on the two sides change the relative Stokes contributions and the resulting EVPA features. We also prescribed the flow velocity and magnetic field. Building on existing wormhole GRMHD studies \cite{Combi:2024ehi,Xia:2026lns}, we could apply our source decomposition to polarized radiative transfer through simulated flows to test whether the EVPA reversal and shifts persist as the flow evolves and after time averaging. Finally, we neglected absorption and Faraday rotation. Including these effects would allow us to assess how propagation through the plasma modifies the polarization signatures.

\begin{samepage}
\begin{acknowledgments}
We thank Xi Wan, Jing-Ze Xia, and Yehui Hou for helpful discussions.
The work is supported by NSFC Grant No.~12275004, 12547132, 12547127, 12588101, 12605110, 12605112, and by the Ningbo Science and Technology Bureau under program Grant No.~2024DJRC010009. Zhenyu Zhang is also supported by the Postdoctoral Science Preferential Funding of Zhejiang Province under Grant No.~ZJ2026086.
\end{acknowledgments}
\end{samepage}

\FloatBarrier

\bibliographystyle{apsrev4-2}
\bibliography{reference}

\onecolumngrid
\appendix

\section{Observer-screen basis and backward transport}
\label{app:transport}

For completeness, we describe the screen basis used in the backward polarization transport. Let $q^\mu$ be the past-directed null tangent. The photon frequency measured by the observer is $\omega_{\rm o}=u_{{\rm o}\mu}q^\mu>0$. We decompose the tangent at the observer as
\begin{equation}
q^\mu=\omega_{\rm o}(n^\mu-u^\mu_{\rm o}),\qquad
u_{\rm o}\cdot n=0,\quad n\cdot n=1.
\label{eq:backward-tangent}
\end{equation}
Here $n^\mu$ is the unit spatial direction of the backward ray in the observer's rest frame. The projector onto the plane orthogonal to this direction and the observer's four-velocity is
\begin{equation}
S^\mu{}_{\nu}=\delta^\mu{}_{\nu}
+u^\mu_{\rm o}u_{{\rm o}\nu}-n^\mu n_\nu.
\label{eq:screen-projector}
\end{equation}
Setting the observer's azimuth to $\phi_{\rm o}=0$, we choose trial horizontal and vertical vectors
\begin{equation}
v^\mu_{\alpha}=(0,0,0,1),\qquad
v^\mu_{\beta}=(0,0,-1,0),
\label{eq:trial-directions}
\end{equation}
in the coordinate order $(t,r,\theta,\phi)$. This fixes the horizontal direction toward increasing $\phi$ and the vertical direction toward decreasing $\theta$.

Projecting the trial vectors as $\widetilde e^\mu_A=S^\mu{}_{\nu}v^\nu_A$ and applying Gram--Schmidt orthonormalization gives
\begin{equation}
\begin{aligned}
e^\mu_{(\alpha)}&=
\frac{\widetilde e^\mu_\alpha}{\sqrt{\widetilde e_\alpha\cdot\widetilde e_\alpha}},\\
w^\mu&=\widetilde e^\mu_\beta
-(e_{(\alpha)}\cdot\widetilde e_\beta)e^\mu_{(\alpha)},\\
e^\mu_{(\beta)}&=\frac{w^\mu}{\sqrt{w\cdot w}}.
\end{aligned}
\label{eq:orthonormal-basis}
\end{equation}
The initial basis obeys
\begin{equation}
e_{(A)}\cdot e_{(B)}=\delta_{AB},\qquad
u_{\rm o}\cdot e_{(A)}=q\cdot e_{(A)}=0.
\end{equation}
We integrate the coordinate form of Eq.~\eqref{eq:transport},
\begin{equation}
\frac{\mathrm de^\mu_{(A)}}{\mathrm d\lambda}
+\Gamma^\mu{}_{\nu\rho}q^\nu e^\rho_{(A)}=0,
\label{eq:basis-ode}
\end{equation}
together with the backward null geodesic. Here $\lambda$ is an affine parameter satisfying $q^\mu=\mathrm dx^\mu/\mathrm d\lambda$, and $\Gamma^\mu{}_{\nu\rho}$ are the Christoffel symbols of the metric. The same transported pair is used to project the emitted polarization at every contributing crossing.

It is also convenient to combine the two basis vectors into $m^\mu=e^\mu_{(\alpha)}+i e^\mu_{(\beta)}$. This vector obeys $q^\nu\nabla_\nu m^\mu=0$, $m\cdot m=0$, and $m\cdot\bar m=2$, where the overbar denotes complex conjugation. The complex screen projection is $f_{{\rm em}\mu}m^\mu$. It is invariant under a photon-gauge transformation $f^\mu_{\rm em}\to f^\mu_{\rm em}+C k^\mu$ for any scalar $C$, since the transported basis remains orthogonal to the ray. Using the transported basis, we evaluate the polarization at every emitting crossing without a separate forward integration of each polarization vector.

\section{Additional intensity and polarization profiles}
\label{app:additional-profiles}

We supplement Sec.~\ref{sec:results} by examining how the additional emission appears in horizontal intensity cuts and how the EVPA profiles evolve over a denser spin sequence.

\subsection{Intensity profiles}
\label{app:intensity}

\begin{figure}[!htbp]
\centering
\includegraphics[width=0.92\textwidth]{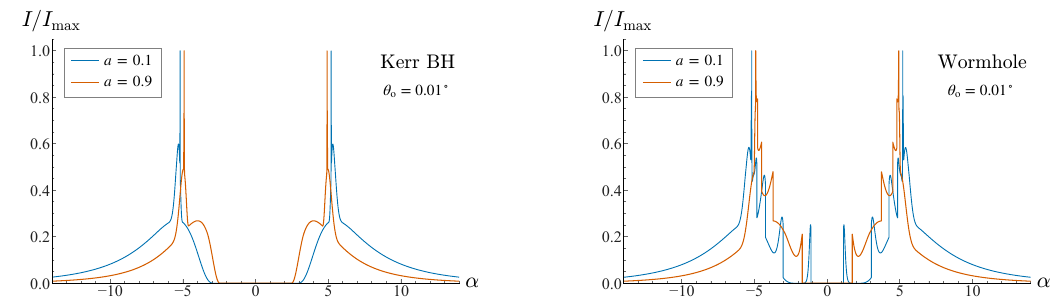}
\caption{Horizontal intensity profiles along $\beta=0$ for Kerr (left) and the wormhole with $\ell=2$ (right), at $\theta_{\rm o}=0.01^\circ$. Blue and orange curves correspond to $a=0.1$ and $0.9$. Each profile is normalized by its own maximum, and $\alpha$ is measured in units of $M$. Additional inner peaks and shoulders are visible in the wormhole profiles.}
\label{fig:intensity}
\end{figure}

Figure~\ref{fig:intensity} compares horizontal intensity cuts through the face-on images at low and high spin. The profiles are approximately symmetric about $\alpha=0$, with narrow bright peaks on either side marking the intersections of the cut with the main ring. Inside these peaks, the Kerr intensity decreases toward the central dark region, whereas the wormhole profiles contain several additional peaks and shoulders and extend farther inward. This additional structure is present at both $a=0.1$ and $0.9$, although its shape and relative brightness change with spin. Each curve is normalized to its own maximum, so the comparison concerns the distribution of intensity within each image.

The emission at smaller screen radii follows from the extended visible flow in the wormhole model. A ray that reaches a black-hole horizon receives no further contribution, whereas a ray crossing the throat can encounter emitting matter on the opposite side. This supplies radiation to parts of the image that are dark in the black-hole comparison. The lensing map determines where the direct and higher-order contributions appear, while the frequency shifts weight their intensities through Eq.~\eqref{eq:intensity}. Together, these effects produce the additional structure inside the main ring.

\begin{figure}[!htbp]
\centering
\includegraphics[width=0.98\textwidth]{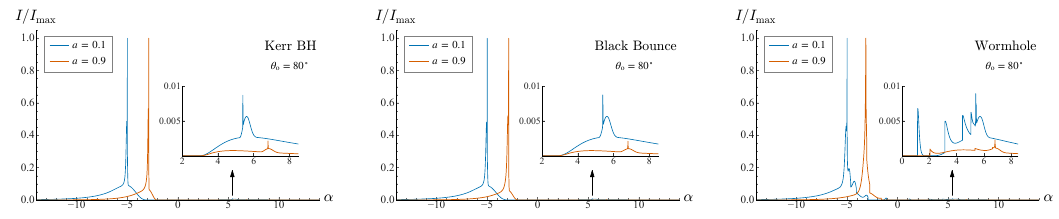}
\caption{Horizontal intensity cuts at $\theta_{\rm o}=80^\circ$ for Kerr (left), a black-bounce black hole with $\ell=1$ (middle), and the wormhole with $\ell=2$ (right). Blue and orange curves show $a=0.1$ and $0.9$. Each curve is normalized by its own maximum, and $\alpha$ is measured in units of $M$. Insets enlarge the faint positive-$\alpha$ side, with different horizontal ranges.}
\label{fig:inclined-intensity}
\end{figure}

At the larger inclination $\theta_{\rm o}=80^\circ$, the intensity cuts become strongly asymmetric (Fig.~\ref{fig:inclined-intensity}). The approaching, negative-$\alpha$ side dominates because of Doppler boosting, while the positive-$\alpha$ side is much fainter. In all three geometries, increasing the spin moves the dominant peak toward smaller $|\alpha|$. Kerr and the black-bounce black hole have similar overall profiles at each spin, but the wormhole retains additional peaks and shoulders closer to the image center.

Because the bright approaching side sets the normalization, the weaker positive-$\alpha$ features are difficult to distinguish on the full vertical scale. The insets reveal this structure: the low-spin wormhole has several distinct maxima at smaller positive $\alpha$ than the main peak in the black-hole profiles. Thus, the additional structure remains present at high inclination, although its prominence differs substantially between the two sides of the image.

\subsection{Spin dependence at fixed throat scale}
\label{app:spin-scan}

\begin{figure}[!htbp]
\centering
\includegraphics[width=0.98\textwidth]{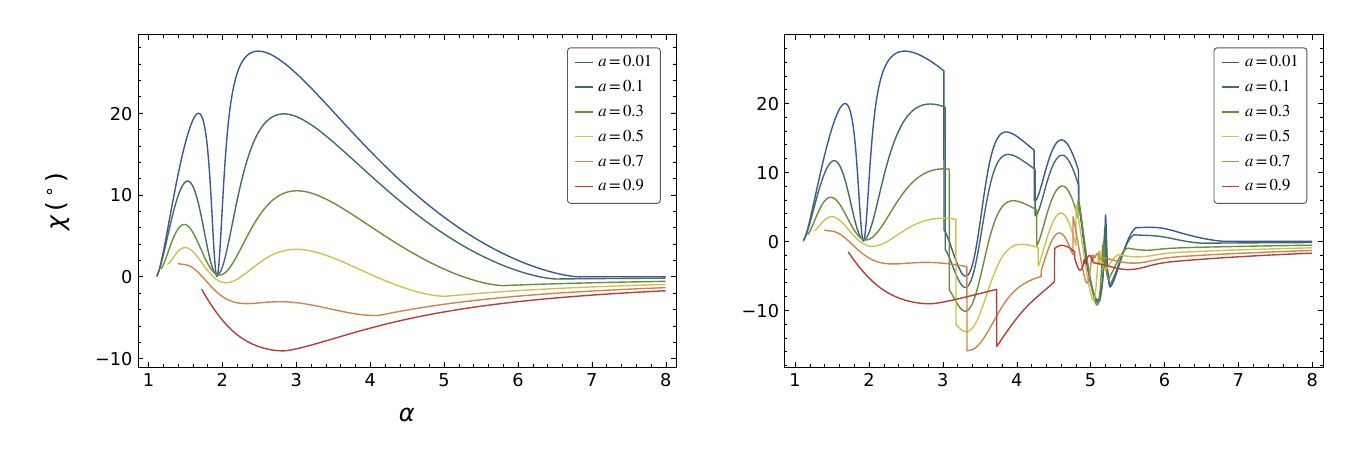}
\caption{Spin dependence of the wormhole EVPA along the positive horizontal screen axis, for $\ell=2$ and $\theta_{\rm o}=0.01^\circ$. Colors denote $a=0.01$, $0.1$, $0.3$, $0.5$, $0.7$, and $0.9$. The left and right panels show the direct-image and total EVPA profiles, respectively. Both panels include radiation from the observer-side and opposite-side inner flow. The screen coordinate $\alpha$ is measured in units of $M$.}
\label{fig:spin-scan}
\end{figure}

Figure~\ref{fig:spin-scan} connects the low- and high-spin EVPA profiles through a denser sequence at fixed $\ell=2$. In the direct image, the low-spin curves show a narrow inner positive peak and a broader outer maximum, associated with the opposite-side and observer-side inner flows, respectively, as identified in Sec.~\ref{sec:origin}. Increasing the spin suppresses both peaks. At $a=0.5$, a weak positive outer maximum remains between negative intervals, whereas the $a=0.7$ and $0.9$ profiles are predominantly negative. The sequence therefore shows how the two-peak pattern gives way to the broad negative minimum at high spin. Farther out, the curves flatten toward small EVPA offsets from the radial direction.

The total profiles retain this broad trend but develop additional excursions at intermediate screen radii. In particular, the negative minima at $a=0.5$ and $0.7$ are much deeper than those in the corresponding direct profiles. Their locations and depths vary across the sequence, and the largest change does not occur at the highest spin. These features arise when higher-order radiation with different polarization directions and intensity weights is added to the direct contribution. Since the total EVPA is determined by the summed $Q$ and $U$, changes in the relative contributions of the image orders can modify both the sign and shape of the profile. The spin dependence of the total image is therefore more complex than that of the direct image.

To interpret this sequence, we note that varying the spin at fixed $\ell$ changes both the geometry and the emitting flow. As $a$ increases, the prograde ISCO moves inward, reducing the extent of the inner flow through Eq.~\eqref{eq:isco}; its conserved energy and angular momentum also change. Meanwhile, the black-hole--wormhole transition shifts with $a$. For $\ell=2$ and $M=1$, the radial metric function at the throat is $\Delta(0)=a^2$, so the low-spin examples lie closer to this transition. The evolving EVPA profiles thus reflect the combined changes in fluid motion, the emitting region, and photon propagation as the spin varies.

\FloatBarrier
\section{Direct-image polarization of throat emission}
\label{app:throat-flow}

To examine how the throat polarization depends on the accretion flow, we compare the ISCO-fed flow with equatorial geodesic free fall from rest at infinity. The latter has $E=1$, $L=0$, and covariant four-velocity
\begin{equation}
u_\mu^{\rm ff}=
\left(-1,-\frac{\sqrt{2M\varrho(\varrho^2+a^2)}}{\Delta},0,0\right).
\label{eq:freefall}
\end{equation}
At fixed $(a,\ell)$, we evaluate both prescriptions on the same direct-image rays from the equatorial throat and use Eq.~\eqref{eq:field} with $\Omega_B=0$ to determine their magnetic fields. This comparison keeps the spacetime and polarization transport fixed while changing the fluid motion and its associated magnetic field.

\begin{figure}[!htbp]
\centering
\includegraphics[width=0.82\textwidth]{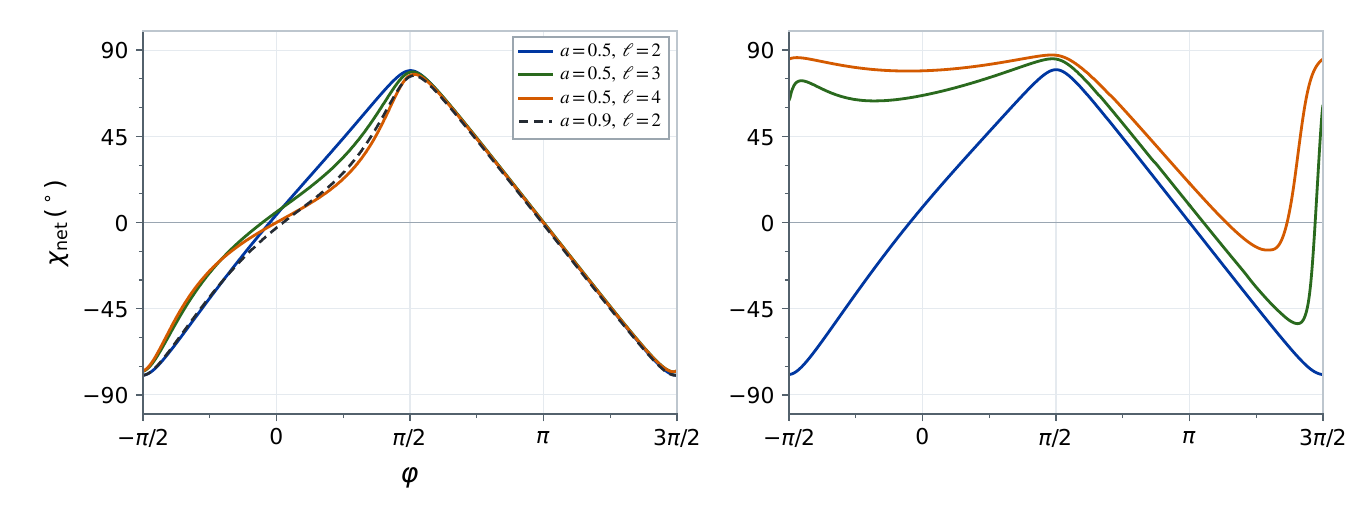}
\caption{EVPA offset $\chi_{\rm net}$ along the direct image of the equatorial throat versus screen azimuth $\varphi$, at $\theta_{\rm o}=80^\circ$. Left: ISCO-fed flow. Right: free fall with $E=1$, $L=0$. Blue, green, and orange solid curves show $a=0.5$ and $\ell=2$, $3$, $4$, respectively. The gray dashed curve ($a=0.9$, $\ell=2$) appears only on the left. The emission is restricted to the equatorial ring at the throat.}
\label{fig:flow-comparison}
\end{figure}

Figure~\ref{fig:flow-comparison} shows the resulting EVPA profiles at $\theta_{\rm o}=80^\circ$. For $a=0.5$ and $\ell=2$, the two flow prescriptions give similar profiles. Increasing $\ell$ to $3$ and $4$ changes the free-fall profiles appreciably, whereas the corresponding ISCO-flow curves remain close over much of the azimuthal range. The resulting differences between the two prescriptions extend across broad angular intervals. Since the EVPA is defined modulo $\pi$, values near $+90^\circ$ and $-90^\circ$ represent nearby directions; the differences discussed here persist beyond these angle-wrapping jumps.

To understand this dependence on the flow, we compare the radial velocities at the throat:
\begin{equation}
|u^r_{\rm th}|_{\rm I}
=\sqrt{1-E_{\rm I}^2}
\left(\frac{\varrho_{\rm I}-\ell}{\ell}\right)^{3/2},\qquad
|u^r_{\rm th}|_{\rm ff}
=\sqrt{\frac{2M}{\ell}+\frac{2Ma^2}{\ell^3}}.
\label{eq:throat-velocities}
\end{equation}
As $\ell$ approaches $\varrho_{\rm I}$, the ISCO-flow radial velocity tends to zero, while the free-fall velocity remains finite. The two flows also carry different angular momenta. Through Eq.~\eqref{eq:field}, these differences in motion change the magnetic-field direction and hence the emitted polarization, accounting for the distinct EVPA profiles at the same throat.

This dependence contrasts with the universal near-horizon polarization of Kerr black holes. The future event horizon is a null surface, and regularity of the electromagnetic field in ingoing coordinates yields the Znajek condition, which relates the poloidal current, magnetic flux, and field-line angular velocity. For stationary, axisymmetric, degenerate fields with nonzero poloidal current, this horizon constraint and the near-horizon behavior of outgoing photons lead to a limiting EVPA determined by the spacetime geometry and viewing configuration, independently of the detailed flow and magnetic-field structure \cite{Hou:2024qqo,Chael:2026fhf,Hou:2026snq}.

In the wormhole geometries considered here, however, the throat is a regular timelike surface with $\Delta(0)>0$. Smooth passage through it does not impose the corresponding Znajek relation on the electromagnetic field. The distinct EVPAs obtained from our two prescriptions show that the throat emission retains a dependence on the flow and its associated magnetic field. This provides a physical distinction between throat polarization in our wormhole model and the universal Kerr horizon limit.

\end{document}